%% file: main.tex
\documentclass[10pt,a4paper]{article}
\usepackage[width=172mm,height=260mm,centering]{geometry}
\usepackage[T1]{fontenc}
\usepackage{amsmath,amssymb,amsthm,mathtools,booktabs}
\usepackage{lmodern}
\usepackage{microtype}
\usepackage{titlesec}
\usepackage[hidelinks,pdfauthor={Robin Wydaeghe},pdftitle={A counterexample to the conjectured optimality of Gaussian Han-Kobayashi coding}]{hyperref}
\titleformat{\section}{\large\bfseries}{\thesection.}{.5em}{}
\titlespacing*{\section}{0pt}{11pt plus 2pt minus 2pt}{4pt}
\titleformat{\subsection}[block]{\normalsize\bfseries}{}{0pt}{}
\titlespacing*{\subsection}{0pt}{7pt}{3pt}
\newtheorem*{result}{Theorem}
\pdftrailerid{}
\begin{document}
\begin{center}
{\LARGE\bfseries A counterexample to the conjectured optimality\\of Gaussian Han--Kobayashi coding\par}
\vspace{9pt}
{\large Robin Wydaeghe\par}
\vspace{4pt}
{\small Department of Information Technology, Ghent University--imec, Belgium,
\href{mailto:robin.wydaeghe@ugent.be}{\texttt{robin.wydaeghe@ugent.be}}\par}
\vspace{3pt}
{\small 15 December 2026\par}
\end{center}
\begin{abstract}
\noindent
Gaussian Han--Kobayashi coding does not always achieve sum capacity on the two-sided Gaussian interference channel. We allow coded time sharing and power control. In our example, the senders use non-Gaussian inputs for about \(0.44\%\) of channel uses. Their sum rate exceeds every Gaussian Han--Kobayashi sum rate by at least \(4.921\times10^{-15}\)~nats per channel use. We give a formal proof in Lean.
\end{abstract}

\section{Channel model and result}
For more than half a century, researchers have studied which rate pairs two senders can achieve on the Gaussian interference channel~\cite{carleial}. Each receiver must recover its intended message from a noisy sum of both signals.

In the Han--Kobayashi scheme~\cite{hk}, each sender splits its message into a common part and a private part. Each receiver decodes both common parts and its own private part. The conjecture is that independent Gaussian signals for all four parts suffice to achieve the full capacity region with coded time sharing and power control.

Beigi~et~al.~\cite{beigi} studied whether Hermite perturbations could improve the rates under power control. On the one-sided channel, higher rates are possible with non-Gaussian inputs at fixed powers~\cite{liu,nair}. In our two-sided example, the sum rate exceeds the supremum over all Gaussian Han--Kobayashi power allocations. Our result contradicts the optimality claim in~\cite[Sec.~9]{khandani}.

Consider the real memoryless channel
\[
 Y_1=X_1+X_2/\sqrt{2}+Z_1,\qquad
 Y_2=X_2+X_1/\sqrt{2}+Z_2\,.
\]
The messages are independent and uniformly distributed. For each message pair, the noise variables are independent and standard normal. The codewords of senders~1 and~2 have energy at most \(nP\) and \(nQ\), respectively, for block length \(n\). The decoders must be measurable. We average over messages and noise. The probability of at least one decoding error must tend to zero as \(n\) grows. We use natural logarithms and express rates in nats per channel use.

Let \(\mathcal G\) be the closure of the Gaussian Han--Kobayashi region with coded time sharing and power control. In each of finitely many states, the four signals are independent Gaussians. The powers may differ from one state to the next. Only the average total powers are subject to the bounds \(P\) and \(Q\). We average the right side of each of the seven inequalities in~\cite{cmg} separately. Thus we take the minimum of the three sum bounds \emph{after} averaging.

\begin{result}
For \(P=512000\) and \(Q=6400\), the following rate pair is achievable.
\[
 R_1=6.514584921748381626,\qquad R_2=0.066185452415463646\,.
\]
For every \((r_1,r_2)\in\mathcal G\), we have
\[
 \begin{aligned}
 R_1+R_2 &= 6.580770374163845272\,,\\
 r_1+r_2 &\le 6.580770374163840351 =: G\,.
 \end{aligned}
\]
\end{result}
\noindent
The decimals are exact. The sum rate \(R_1+R_2\) exceeds \(G\) by \(4.921\times10^{-15}\)~nats per channel use.

\input{lower}
\newpage
\input{upper}
\input{end}

\end{document}

%% file: lower.tex
\section{Achievability}\label{sec:lower}
Sender \(i\) transmits \(X_i=C_i+V_i\). Here \(C_i\) is the common signal and \(V_i\) is the private signal. All four codewords follow the same sequence of three states.
The total power pairs in states \(\mathrm{E}\) and \(\mathrm{R}\) are \((e,f)\) and \((\ell,m)\), respectively. Sender~1 uses private power \(u_{\mathrm{E}}\) in \(\mathrm{E}\) and sender~2 uses private power \(v_{\mathrm{R}}\) in \(\mathrm{R}\). In each state the signals are independent with zero means and the following variances.
\[
\begin{array}{c@{\qquad}c@{\qquad}cccc}
 \text{State}&\text{Fraction}&C_1&V_1&C_2&V_2\\ \hline
 \mathrm{B}&\lambda_{\mathrm{B}}&0&(P-\lambda_{\mathrm{E}} e-\lambda_{\mathrm{R}}\ell)/\lambda_{\mathrm{B}}&(Q-\lambda_{\mathrm{E}} f-\lambda_{\mathrm{R}} m)/\lambda_{\mathrm{B}}&0\\
 \mathrm{E}&\lambda_{\mathrm{E}}&e-u_{\mathrm{E}}&u_{\mathrm{E}}&f&0\\
 \mathrm{R}&\lambda_{\mathrm{R}}&\ell&0&m-v_{\mathrm{R}}&v_{\mathrm{R}}
\end{array}
\]
We take \(\lambda_{\mathrm{B}}=1-\lambda_{\mathrm{E}}-\lambda_{\mathrm{R}}\). The average powers are then exactly \(P\) and \(Q\). All signals in states \(\mathrm{B}\) and \(\mathrm{R}\) are Gaussian.
We use state \(\mathrm{E}\) for about \(0.44\%\) of channel uses. We perturb the three active signals in \(\mathrm{E}\) without changing their means or variances.
\newpage
\noindent In state \(\mathrm{E}\) we use three independent variables with densities \(\phi L_b\). Here \(\phi\) is the standard normal density, \(\operatorname{He}_k\) is the probabilists' Hermite polynomial of degree \(k\) and
\[
 L_b=1+b\operatorname{He}_4+\mathbf{1}_{\{b<0\}}b^2\operatorname{He}_8,
 \qquad (b_{C_1},b_{V_1},b_{C_2})=0.00015\,(0.00373,1,-9.2)\,.
\]
Since \(\phi\operatorname{He}_k=(-1)^k\phi^{(k)}\), integration by parts gives unit mass, zero mean and unit variance. For \(b\ge0\), \(L_b\ge1-6b\).
For the negative coefficient, subtracting \(b^2(x^4-14x^2-424)^2\) from
\(L_b(x)\) leaves a quadratic in \(x^2\) with minimum above \(0.4349\). We scale each variable so that its variance agrees with the table on page~1.

Receiver \(i\) decodes and subtracts \(C_i,C_j/\sqrt2,V_i\) in that order,
where \(j\ne i\). Write \(W_{i,k}\) for the residual after \(k\) correct
subtractions. Thus \(W_{i,0}=Y_i\) and \(W_{i,3}=V_j/\sqrt2+Z_i\).
By independence, the mutual information at step \(k\) in each state is \(h(W_{i,k-1})-h(W_{i,k})\). Let \(I_{ik}\) be the average of this difference over the states. At fixed variance the Gaussian distribution has the highest entropy. The difference can still be larger for non-Gaussian inputs if the entropy after subtraction decreases more than the entropy before subtraction.

Let \(r_{ik}\) be the rate of the layer decoded at step \(k\) by receiver \(i\). Both receivers decode \(C_1\), so we choose \(r(C_1)\) below both \(I_{11}\) and \(I_{22}\). In the matrix below, rows index receivers and columns index decoding steps.
{\small
\[
\begin{array}{c@{\quad}cc}
 i&r(C_i)&r(V_i)\\ \hline
 1&0.036404127435019128&6.478180794313362498\\
 2&0.012260636876075930&0.053924815539387716
\end{array}
\qquad
10^{21}\bigl(I_{ik}-r_{ik}\bigr)_{i,k}\ \ge\
\begin{pmatrix}212165&292&811\\211785&822&814\end{pmatrix}\,.
\]
}

For comparison, we keep the powers, state fractions and decoding order fixed and use Gaussian inputs. With the perturbation, the rate bounds for both common messages are higher. For sender~1 the private rate bound is lower by almost the same amount. For sender~2 it is unchanged because \(V_2=0\) in \(\mathrm{E}\).

We divide each standardized density by \(\phi\). For a residual of variance \(A\), denote this ratio by \(1+g\). To find \(1+g\), replace each
\(\operatorname{He}_k\) in a layer density ratio by \((d/A)^{k/2}t^k\), where \(d\)
is the received variance of that layer. Multiply the polynomials, then replace \(t^k\)
by \(\operatorname{He}_k\). To see why, multiply the characteristic functions and recall that the Fourier transform of \(\phi\operatorname{He}_k\) is
\((\mathrm{i}t)^k\exp(-t^2/2)\). For the logarithmic remainder, we need a lower bound on \(1+g\). Under the Gaussian reference law, \(1+g\) is the conditional expectation of the product of the input ratios given the sum. Hence \(1+g\ge m_*>2/5\), where \(m_*\) is the
product of the lower bounds for the layers present. For the negative
coefficient we use the exact quadratic minimum.

Twice the residual entropy is \(\log(2\pi\mathrm{e}A)-\Delta\), where
\(\Delta=2\mathbb E_\phi[(1+g)\log(1+g)]\). Integrating the finite geometric
expansion of \(2/(1+g)\) twice and using \(\mathbb E_\phi g=0\) gives
\[
0\le \Delta-2\sum_{k=2}^7\frac{(-1)^k\mathbb E_\phi[g^k]}{k(k-1)}
=2\mathbb E_\phi\left[g^8\int_0^1\frac{(1-s)s^6}{1+sg}\,\mathrm{d}s\right]
\le\frac{\mathbb E_\phi[g^8]}{28m_*}\,.
\]
We compute the moments with
\(\mathbb E_\phi[X^{2j}]=(2j-1)!!\) and use rational bounds on the logarithms.

\subsection*{Code construction}
The state fractions have a common denominator \(10^{40}\). We use as many complete periods of this length as possible in the first \(n(1-10^{-20})\) uses. Both senders transmit zeros in the remaining positions. Each layer of rate \(r\) has \(\lceil\exp(nr)\rceil\) codewords. We draw symbols independently across words, layers and coordinates. Since \(R_i=r(C_i)+r(V_i)\), each of the \(\lfloor\exp(nR_i)\rfloor\) messages can be assigned a distinct pair of indices. After decoding, we recover the message from the pair of indices. We assign unused pairs to a fixed message.

For a candidate word \(x\) and residual block \(t\), the score is \(\log[p(t\mid x)/p(t)]\). We use the conditional and marginal densities under the random coding law. At each step we select the first word with score above \(n(r+\tau)\), where \(\tau=10^{-19}\). If no score exceeds the threshold, we use a fixed default. These comparisons are measurable.

For a fixed message pair, consider the six tests with the correct codewords from all previous steps subtracted. The expected score per use for the true word at step \(k\) of receiver \(i\) tends to \((1-10^{-20})I_{ik}\). Each margin is at least \(292\times10^{-21}\). Since all layer rates are below 7,
\((1-10^{-20})(r_{ik}+292\times10^{-21})>r_{ik}+2\tau\).
The log densities grow at most quadratically and the fourth moments are finite. By independence the score has variance \(O(n)\). By Chebyshev's inequality, the probability that the correct codeword fails the test tends to zero.

Each incorrect codeword is independent of \(t\), so its likelihood ratio has conditional
mean one. By Markov's inequality and a union bound over at most \(\exp(nr)\) incorrect words, the probability that any incorrect score exceeds the threshold is at most \(\exp(-n\tau)\).
Suppose a receiver first makes an error at step \(k\). All earlier subtractions at that receiver were correct, so the residual and the decision at step \(k\) are the same as in the corresponding test.

If the energy of \(C_i+V_i\) exceeds the budget, sender \(i\) transmits zeros. The decoding rule stays the same. Before replacement, each energy has variance \(O(n)\) and mean at most \(1-10^{-20}\) times its budget. By Chebyshev's inequality the probability of either replacement tends to zero. We average the six error bounds and the two replacement bounds over messages. For each \(n\) we can therefore choose four codebooks whose average probability of error is at most the sum of these bounds. This sum tends to zero.

%% file: upper.tex
\section{Gaussian upper bound}\label{sec:upper}
In any one state the transmit powers may exceed \(P\) and \(Q\). We therefore use an affine bound that we can average over the states.

In one state let \(p,q\) be the total powers and \(u,v\) the private powers,
with \(0\le u\le p\) and \(0\le v\le q\). Put
\[
 A=1+p+q/2,\quad N=1+q+p/2,\quad X=(1+u/2)^{-1},\quad Y=(1+v/2)^{-1}\,.
\]
Let \(S,T,D\) be twice the right sides of the three Gaussian sum-rate inequalities in~\cite{cmg}. Then
\[
\begin{gathered}
 f_1=Y+2X(1-Y),\qquad g_1=X+2Y(1-X),\\
 S=\log A+\log f_1,\qquad T=\log N+\log g_1,\\
 D=\log[2+(q/2-1)X]+\log[2+(p/2-1)Y]\,.
\end{gathered}
\]
For example, \(S=\log(AY)+\log(1+vX)\). For \(D\) we regroup the factors of \((1+u+q/2)Y(1+v+p/2)X\). Since \(2(r_1+r_2)\le\min\{\mathbb E S,\mathbb E T,\mathbb E D\}\), it suffices to prove
\begin{equation}\label{eq:plane}
 F:=S+\beta T+\eta D\le I+\pi_p p+\pi_q q,\qquad
 I=2(1+\beta+\eta)G-\pi_pP-\pi_qQ\,.
\end{equation}
All four coefficients \(\beta,\eta,\pi_p,\pi_q\) are positive. Thus
\(2(1+\beta+\eta)(r_1+r_2)\le\mathbb E F\le2(1+\beta+\eta)G\).
By continuity, the same bound holds on the closure.

We use five affine bounds on \(F\). Each has intercept at most \(I\) and slopes at most \(\pi_p,\pi_q\). To choose the slopes, take \(u=p,\ v=0\). Then \(F\) equals
\[
 F_0(p,q)=(1+\eta)\log A+\beta\left(\log N+\log\frac{2(1+p)}{2+p}\right)\,.
\]
Set \((\pi_p,\pi_q)=\nabla F_0(p_0,q_0)\). The values of \(p_0,q_0,\beta,\eta\) are on page~\pageref{sec:params}. In particular, \(0<2\eta<\beta<1\).

If \(u\ge2\) or \(v\ge2\), we can set one private power to zero without decreasing \(F\). If \(X\le1/2\), set \(Y=1\) without changing either total power. Then \(f_1\) cannot decrease.
By \(\log z\le z-1\), the increase in \(\log g_1\) is at least
\(2(1-X)(1-Y)/(2-X)\ge(1-Y)/2\).
The loss in \(D\) is at most \((1-p/2)(1-Y)/(1+p/2)\le1-Y\).
Thus the gain in \(F\) is at least \((\beta/2-\eta)(1-Y)\ge0\). If \(Y\le1/2\), the same argument with
\(X=1\) gives a gain of at least \((1/2-\eta)(1-X)\) in \(F\).

If \(X,Y\ge1/2\), then \(g_1\ge1\) and
\[
 5/2-f_1-g_1=2(X-1/2)(Y-1/2)+2(1-X)(1-Y)\ge0\,.
\]
Thus \(\log f_1+\beta\log g_1\le1/2\). Also \(D\le\log A+\log N\)
since \(u\le p,\ v\le q\). For the first affine bound we replace
the logarithms in \((1+\eta)\log A+(\beta+\eta)\log N+1/2\)
by their tangents at \(A_0\) and \(1.01N_0\), respectively.
Here subscript \(0\) denotes evaluation at \((p_0,q_0)\).

\subsection*{Bounds with one private signal}
For the other four bounds we take \(v=0\) (case E) or \(u=0\) (case R). Write \(x\) for the power of the sender with only a common signal and \(y,w\) for the total and private powers of the other sender. We split each case at \(x=k:=6482\). We use \(V,M\) to estimate the tangent error. With \(\delta=10^{-27}\) and the powers from Section~\ref{sec:lower}, set
\[
\begin{array}{c@{\qquad}ccc@{\qquad}rr}
 & (x,y,w)&(a,b)&(r,s)&V&M\\
 \mathrm E &(q,p,u)&(1,\beta)&(f+\delta,e+\delta)&241\times10^9&36\times10^4\\
 \mathrm R &(p,q,v)&(\beta,1)&(\ell+\delta,m+\delta)&500\times10^9&70\times10^4
\end{array}
\]
Put \(J=1+y+x/2,\ L=1+x+y/2\) and \(h=1/(w+2)\).
Substitution gives \(F=W(x,y)+B(x,h)\), where
\begin{align*}
 W(x,y)&=a\log J+b\log L+\eta\log(1+y/2),\\
 B(x,h)&=b\log[2(1-h)]+\eta\log[2+(x-2)h]\,.
\end{align*}
For \(x\le k\), \(B\) is concave in \(h\) with derivative
\(-b+\eta(x-2)/2\le0\) at zero since \(\eta(k-2)\le2\beta\). In case E, \(h\ge1/(y+2)\), so
\(F\le F_0(p,q)\). We use the tangent to the concave function \(F_0\)
at \((p_0,q_0)\). In case R, \(B\le B(x,0)=(b+\eta)\log2\).
We add this constant to the tangent to \(W\) at \((r,s)\).

For \(x\ge k\) we maximize \(B\) over the larger interval
\(-2/(x-2)<h<1\). The derivative with respect to \(h\) is zero at
\(h_*=(\eta-2b/(x-2))/(b+\eta)\). Hence
\[
 B(x,h)\le H(x):=b\log\frac{2bx}{(b+\eta)(x-2)}
                  +\eta\log\frac{\eta x}{b+\eta}\,.
\]
In both cases we use the tangent to \(W+H\) at \((r,s)\). Whenever \(H\) lies above its tangent, we show that \(W\) lies at least as far below its own.

For \(z>0\) put \(\psi(z)=z-1-\log z\). Then
\[
 2\psi(z)\ge\frac{3(z-1)^2}{1+2z}\ge\frac{(z-1)^2}{1+|z-1|}\,.
\]
The difference in the first inequality is zero at \(1\) and has
derivative \(2(z-1)^3/[z(1+2z)^2]\).
Apply \(\log z\le z-1\) to \(x(r-2)/[r(x-2)]\) and the first inequality
to \(x/r\). The two inequalities give
\[
 H(x)-H(r)-H'(r)(x-r)\le (x-r)^2K(x),\qquad
 K(x)=\frac{2b}{r(r-2)(x-2)}-\frac{3\eta}{2r(r+2x)}\,.
\]
Let \(J_*\) and \(L_*\) be the values of \(J\) and \(L\) at \((r,s)\). Set
\(t=|J/J_*-1|,\ z=|L/L_*-1|,\ c=2J_*/3,\ d=4L_*/3\).
Then \(U=ct+dz\ge|x-r|\) since \(3(x-r)=4(L-L_*)-2(J-J_*)\).
In both cases \(c^2/a+d^2/b\le V\) and \(\max(c/a,d/b)\le M\).
Twice the difference between the tangent to \(W\) and \(W\) is at least
\begin{align*}
 2a\psi(J/J_*)+2b\psi(L/L_*)
 &\ge\frac{at^2}{1+t}+\frac{bz^2}{1+z}
 \ge\frac{U^2}{c^2(1+t)/a+d^2(1+z)/b}\\
 &\ge\frac{U^2}{V+MU}\ge\frac{(x-r)^2}{V+M(x+r-2k)}\,.
\end{align*}
We used the Cauchy--Schwarz inequality in the second step. In the last step we use the monotonicity of \(U^2/(V+MU)\) for \(U\ge0\). Also \(|x-r|\le x+r-2k\) since \(x,r\ge k\). To compare the two tangent errors, it now suffices to prove
\[
 (x-2)(r+2x)\{1-2K(x)[V+M(x+r-2k)]\}\ge0\,.
\]
In each case the left side is a quadratic in \(x-k\) with three positive coefficients. Since \(x-k\ge0\), both tangents are upper bounds throughout \(x\ge k\).

Their slopes are
\[
 t_x=\frac{a}{2J_*}+\frac{b}{L_*}+H'(r),\qquad
 t_y=\frac{a}{J_*}+\frac{b}{2L_*}+\frac{\eta}{s+2}\,.
\]
The intercept is \(W(r,s)+H(r)-t_xr-t_ys\). With the shift \(\delta\),
\((t_x,t_y)\) is componentwise below \((\pi_q,\pi_p)\) in case E and
\((\pi_p,\pi_q)\) in case R.
We checked the coefficients and all slope comparisons using rational arithmetic.
For the five intercepts we used rational bounds on the logarithms.
Each intercept is below \(I\) by more than \(1.8\times10^{-18}\).
We have now proved~\eqref{eq:plane} in all five cases.

%% file: end.tex
\section*{Exact parameters and verification}\label{sec:params}
\vspace{-2pt}
{\small
\[
\begin{array}{rl@{\qquad}rl}
\beta&0.999735622430187654689872927529346009469&\eta&0.000308515762316665101528065758264198828712\\
p_0&512106.821918774044253586059709483209294&q_0&6313.16357145296051828961458051146252972\\
e&510028.462120150740543597880022773672652&\ell&504767.56167764332259437286123829426455\\
f&7997.08985384229776785787965434941543943&m&12281.1389575199716006791810054432273421\\
u_{\mathrm{E}}&17113.7314892799905358194364272154229508&v_{\mathrm{R}}&3282.50806673639413931647131446062556323\\
\lambda_{\mathrm{E}}&0.0043597464610257318065807872107857223782&\lambda_{\mathrm{R}}&0.0133202492156024600551685342859397260232
\end{array}
\]
}
The Lean proof and \texttt{check.py} can be found at \url{https://github.com/rwydaegh/gaussian-hk}. We convert nats to bits in \texttt{Witness.lean} by dividing by \(\log 2\), as in~\cite{mergen}. Lean~4.36.0 checked \texttt{concrete\_counterexample}. Lean4Lean independently checked \texttt{Noiseberg.disproof}, the negation of the universal equality in~\cite{mergen}.

\section*{Contributions}
Robin Wydaeghe directed the research and helped develop the tools for coordinating OpenAI Codex agents. He refined how the agents divided the work, shared results and checked one another's arguments. The agents found the counterexample, developed the proof, wrote the Lean and Python code and drafted the manuscript. Wydaeghe reviewed the manuscript.
\input{refs}

%% file: refs.tex
\begingroup
\footnotesize
\setlength{\topsep}{1pt}
\endgroup